\documentclass[journal]{IEEEtran}

\usepackage{amsmath,amssymb,amsfonts}  
\usepackage{bm}  
\usepackage{graphicx}   
\usepackage[caption=false,font=footnotesize]{subfig}
\usepackage{adjustbox}  

\usepackage{booktabs}           \usepackage{xurl}
\usepackage{amsmath,amssymb,amsfonts,bm}
 
\usepackage{amsthm}
\newtheorem{theorem}{Theorem}
\newtheorem{proposition}{Proposition}
\newtheorem{lemma}{Lemma}

\usepackage{algorithm,algpseudocode}
\usepackage{booktabs,array}
\usepackage{tikz}
\usetikzlibrary{arrows.meta,positioning,fit,calc}
\usepackage{cite}  
\usepackage{array}                     
\usepackage{multirow}                  
\usepackage[table]{xcolor}             
\usepackage{xspace}                    
\usepackage{siunitx}                   
\usepackage{cite}                      
\usepackage{url}                       
\usepackage[caption=false,font=footnotesize]{subfig}  
\usepackage{placeins}                  
\usepackage{stfloats}                  
\usepackage{balance}                   
\usepackage{textcomp}

\usepackage{graphicx}
\usepackage[caption=false,font=footnotesize]{subfig}
\usepackage[hidelinks]{hyperref}       
\extrafloats{100}                      

\ifCLASSINFOpdf

\begin{document}
%
\title{ Taming AI Data Center Power Ramps With Changepoint Detection and Energy Storage Control}
%
%
%

\author{Nardos~Belay~Abera,~\IEEEmembership{Student~Member,~IEEE,}
        Petr~Musilek,~\IEEEmembership{Senior~Member,~IEEE,}
        and~Yize~Chen,~\IEEEmembership{Member,~IEEE}
\thanks{N. B. Abera, P. Musilek, and Y. Chen are with the Department of
Electrical and Computer Engineering, University of Alberta, Edmonton, Canada Emails: \{nbelay; pmusilek; yize.chen\}@ualberta.ca.}
}

%
%

\markboth{IEEE Transactions on Smart Grid}%
{Shell \MakeLowercase{\textit{et al.}}: Bare Demo of IEEEtran.cls for IEEE Journals}
%



\maketitle

\begin{abstract}
Artificial intelligence (AI) data centers exhibit rapid power fluctuations, as large numbers of processors running heterogeneous workloads cause sharp sub-second power swings, creating significant grid ramp-rate challenges.  Hybrid energy storage systems (HESS) offer a promising solution to mitigate these fluctuations. However, designing computationally efficient controllers
that can handle the stochastic and heterogeneous nature of these power
profiles remains a challenge. This paper proposes a novel workload-aware hybrid energy storage system  control framework for mitigating fast power fluctuations.
The core idea is to decompose AI power profiles by timescale using a lightweight adaptive changepoint detection, which extracts dominant power transitions from stochastic workload traces as a piecewise-constant battery reference and leaves the residual high-frequency fluctuations to a supercapacitor (SC). Exploiting the structure of the
resulting battery--SC  control problem, we develop closed-form optimal
control laws that coordinate both devices in real time without iterative
optimization. The framework is validated on experimentally measured graphics processing unit  (GPU) power traces from training and inference workloads, capturing the heterogeneity of AI power profiles, for both distributed (rack-level) and centralized (row-level) HESS. At the row level, the HESS reduces the mean and 95th-percentile ramp rates by 91.5\% and 91.6\% during training and by 75.0\% and 77.9\% during inference, respectively. Compared with an exact mixed-integer optimization baseline, the proposed controller achieves a comparable ramp-rate reduction and battery
degradation while significantly reducing the computation time. Overall, the framework provides a scalable and practical solution for
integrating HESS into AI data centers.
\end{abstract}


%
\IEEEpeerreviewmaketitle

\section{Introduction}
\IEEEPARstart{T}{he} rapid growth of artificial intelligence (AI) is
reshaping data center power demand. Training and serving large language
models (LLMs) rely on large graphics processing unit (GPU) clusters that
consume substantial electricity and, more critically, introduce rapid and
large power fluctuations. The North American Electric Reliability
Corporation (NERC) identifies rapid demand fluctuations and cyclical ramping
as key traits of emerging large loads, including AI data
centers~\cite{nerc2025large}, and the Alberta Electric System Operator (AESO)
flags their steep ramp rates as a challenge for grid balancing, voltage
stability, and power quality~\cite{aeso2026datacenter}.

\begin{figure}[!t]
    \centering
    \includegraphics[width=\columnwidth]
    {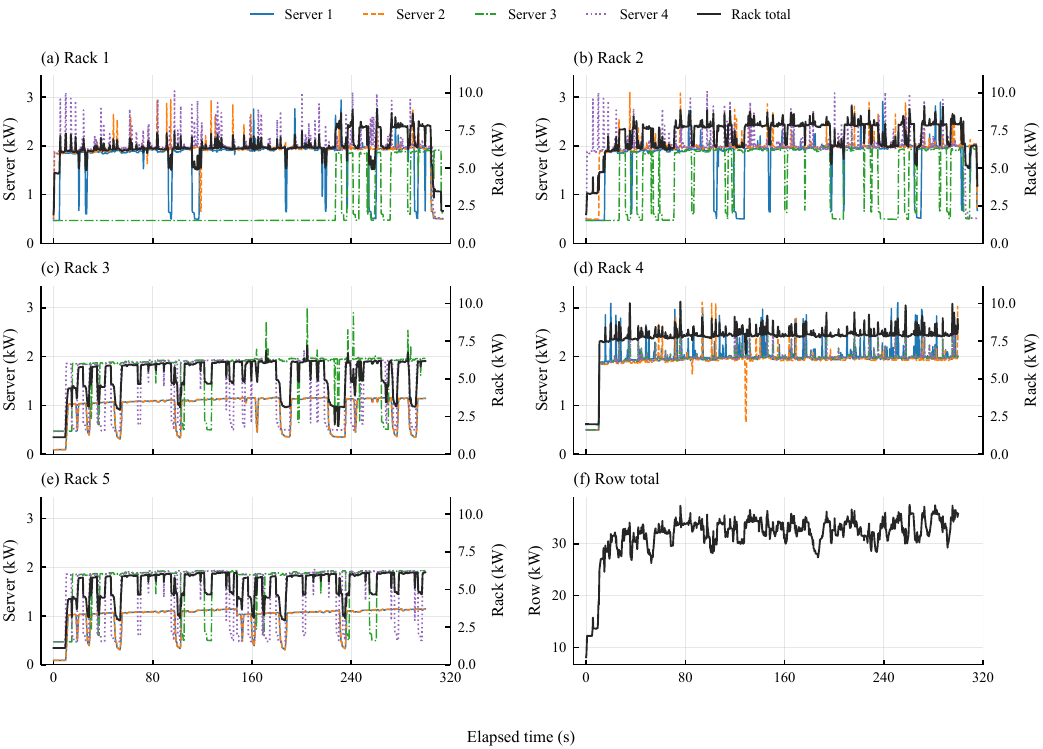}
    \caption{Measured GPU power during LLM inference:
    (a)--(e) server- and rack-level power profiles under
    heterogeneous workloads with large swings; and (f) aggregate row demand.}
    \label{fig:inference_server_rack_row_power}
\end{figure}

These fluctuations, which occur on sub-second to second timescales, arise from the computational characteristics of AI workloads. In modern LLM training, a large number of synchronized GPUs alternate between compute and communication phases, producing large power swings~\cite{choukse2025power}, whereas inference varies irregularly with request arrivals, token lengths, dynamic batching,
and prefill--decode phases, as shown in Fig.~\ref{fig:inference_server_rack_row_power}. Their magnitude and timing further depend on
model architecture, tensor parallelism, and GPU
hardware~\cite{patel2024splitwise,li2026smoothing}. Correlated across GPUs and racks, they aggregate into frequent, unpredictable large power ramps at the single point of interconnection (POI) in the power grid, which challenge voltage and frequency
regulation and may excite harmful grid
oscillations and raise fault ride-through concerns~\cite{choukse2025power,nerc2025large}.

Computing-side ramp mitigation, such as GPU power capping or batch-size
control~\cite{choukse2025power}, can reduce fluctuations but at the costs of increasing AI serving latency, risking violations of service-level objectives (SLOs), and reducing throughput, limiting how aggressively these methods can
suppress ramps as the grid requires.  Behind-the-meter storage avoids this trade-off by leaving computing untouched, and industry adoption is accelerating: Aligned Data Centers plans a
31\,MW/62\,MWh battery alongside a new data center in the Pacific
Northwest~\cite{skidmore2025aligned}. Batteries offer high energy density but limited power
and degrade under frequent cycling~\cite{xu2018}, while supercapacitors (SCs) offer high power density  but have low energy density. Hybrid energy storage systems (HESSs) emerge as integrating 
batteries' energy capacity with SCs' high power capability.
The battery supplies or absorbs energy during sustained changes in
demand, while the SC responds to brief power spikes and dips.
By assigning fast fluctuations to the SC, an HESS can reduce
grid-facing power ramps and limit rapid battery cycling without
changing how computing workloads are executed~\cite{ko2025mitigation,you2026source}.

Most existing HESS controllers for ramp-rate mitigation in AI data centers
are optimization-based, including model predictive control
(MPC)~\cite{ko2025mitigation,you2026source}. Their
performance improves with longer prediction horizons, but so does the
computational burden: each step requires accurate forecasts and an iterative
solve, which is difficult at the sub-second timescales of AI
workloads~\cite{abera2026coordinated}. The resulting update delays prevent the storage from reacting promptly, degrading ramp-rate regulation and battery utilization~\cite{abera2026battery}. Mutually exclusive charging and discharging further adds nonconvexity, leading to mixed-integer formulations~\cite{li2016sufficient}. Heuristic and offline-trained policies reduce complexity but may yield suboptimal power allocation~\cite{ko2025mitigation,you2026source}.  Recent approaches for smoothing AI compute demand also face several challenges. Fast, workload-aware decomposition is currently missing to separate sustained power transitions from short-term fluctuations in real time~\cite{ko2025mitigation,you2026source,gunther2022structured}; and current research focus mainly on training, overlooking the irregular inference fluctuations caused by request arrivals, dynamic batching, and prefill--decode transitions \cite{mou2026stochastic,ko2025mitigation,chen2026gridmode}. More importantly, their computational complexity hinders
real-time deployment, and no low-complexity control algorithm has been validated on experimentally measured power traces across both training and inference workloads.

To address the aforementioned limitations, this paper goes beyond our previous modeling work by developing a novel computationally efficient, workload-aware HESS framework for mitigating rapid power fluctuations in AI data centers~\cite{abera2026battery}. The proposed framework integrates online data center power decomposition, optimal battery--SC coordination, and is evaluated under real LLM training and inference workloads. The main contributions are summarized as follows:

\begin{enumerate}
\item \emph{Adaptive workload-aware power decomposition:} A fast sliding-window
least absolute shrinkage and selection operator (LASSO) changepoint detector
with Bayesian information criterion (BIC)-based regularization identifies
dominant workload-induced power transitions, which define the battery
reference, while the high-frequency residual defines the SC reference.

\item \emph{Computationally efficient optimal controller:} A closed-form ramping control policy is derived from the Karush--Kuhn--Tucker (KKT) conditions for block-wise reference tracking under mutually exclusive charging and discharging, with global optimality established despite the nonconvexity. The terminal energy is proven monotonic in the Lagrange multiplier, enabling bisection with
$\mathcal{O}(N)$ complexity per iteration instead of mixed-integer quadratic programming (MIQP).

\item \emph{Experimental validation and deployment analysis:} Server-level
power traces are measured from real LLM training and inference workloads
across model architectures, GPU platforms, tensor-parallel configurations,
and request rates. They are used to evaluate distributed rack-level and centralized row-level HESS, quantifying the effect of workload diversity on ramp-rate mitigation and battery degradation, and to compare the controller with an MIQP baseline in
performance and computation time.
\end{enumerate}

The remainder of this paper is organized as follows.
Section~\ref{sec:related} reviews related work. Section~\ref{sec:model}
formulates the problem, and Section~\ref{sec:model2} presents the proposed
HESS control framework. Section~\ref{sec:results} presents the simulation
results and performance evaluation, and Section~\ref{sec:conclusion}
concludes the paper.

\section{Related Work}
\label{sec:related}

\subsection{Computing-Side Power Ramp Mitigation}

Computing-side approaches mitigate AIDC power fluctuations through
GPU power capping, batch-size adjustment, and workload scheduling.
Recent studies exploit inference batch size for grid support
\cite{liang2026gputogrid} and chunked prefill scheduling to reduce
GPU power ramps \cite{li2026smoothing}. However, their effectiveness
depends on input context lengths and request arrival patterns,
with limited control over decode-stage fluctuations due to
autoregressive token generation. Moreover, modifying workload
execution introduces a trade-off between power smoothing and
service latency. These limitations motivate storage-based approaches
to mitigate power fluctuations independently of computing-side
decisions while satisfying workload execution.

\subsection{Hybrid Energy Storage for Power Smoothing}

HESSs, combining
batteries and SCs, have been
widely investigated for power smoothing in
renewable generation, smart grids, and electric
vehicles. Existing approaches employ frequency
decomposition, filtering, and optimization-based
control to allocate slower power variations to
batteries and rapid fluctuations to SCs
\cite{wan2021probabilistic,manandhar2019energy,
lee2024novel,zhao2025robust}.
However, unlike conventional applications, AI data centers
(AIDCs) exhibit a heterogeneous
and highly dynamic power demand influenced by
multiple factors, including workload characteristics,
GPU utilization, request arrival patterns, and
computing configurations. These factors introduce
abrupt power transitions and nonstationary
fluctuations across multiple timescales,
motivating the development of HESS control
strategies tailored to AIDC power ramp mitigation.

\subsection{Hybrid Energy Storage Systems for AI Data Centers}

Energy storage has been studied as a means of mitigating power
fluctuations in data centers. Recent work \cite{zheng2017hybrid}
investigated hybrid battery--supercapacitor storage for peak shaving
and power capping, while \cite{mou2026stochastic} developed a risk-aware
neural policy for battery dispatch that accounts for operating costs,
degradation, and safety. Recent studies have addressed power
fluctuations in AI data centers using frequency decomposition with
coordinated HESS control
\cite{ko2025mitigation} and frequency-based power allocation with
differentiable predictive control \cite{you2026source}.
Grid-mode-aware model predictive control \cite{chen2026gridmode} and
Bayesian-optimized HESS control \cite{mohammadi2026gridmode} further
address power ramping, storage degradation, and grid interactions.

Optimization-based controllers can incur substantial computational
cost, while simpler heuristic approaches may yield suboptimal solutions. The reviewed studies have two limitations in the context of HESS control: a lack of explicit detection of workload-driven power
transitions and limited evaluation of computational cost and
control performance across diverse LLM training and inference
workloads. To address these gaps, we use online LASSO to detect changes in
measured power and generate storage power references, which a
computationally efficient closed-form HESS policy tracks. We
evaluate the approach using measured power traces from LLM training
and inference and compare its performance with an MIQP baseline.

\section{Problem Formulation}
\label{sec:model}

\subsection{AI Workload Characterization} 
We consider the measured power demand of an AI data center at
the rack or row level. AI workloads exhibit rapid power fluctuations at
sub-second timescales, and their characteristics depend strongly on the
workload type. To capture these diverse behaviors, two representative
large language model (LLM) workloads are considered: inference and
training. In both cases, GPU board power is measured using the NVIDIA
Management Library (NVML)~\cite{nvidia_nvml} with host-side timestamps
and aggregated to obtain rack- and row-level power traces. 

\textit{LLM inference:} During inference, new AI user queries introduce bursts of prefill work. Prefill phase processes the input tokens in parallel and builds the
key--value (KV) cache. It is typically compute-bound, and longer prompts
generally require more computation. Subsequent decode phase generates one output token at a time, and is typically limited by memory bandwidth at small batch sizes, because each step reads the model weights and cached attention
states~\cite{patel2024splitwise, abera2026coordinated}. With continuous batching, as used in vLLM~\cite{kwon2023vllm}, the number of active sequences varies as requests enter and leave the batch, so variations in batch size, input sequence length, and generated output length change the amount and mix of
prefill and decode work.

\begin{figure}[t]
    \centering
    \includegraphics[width=\columnwidth]{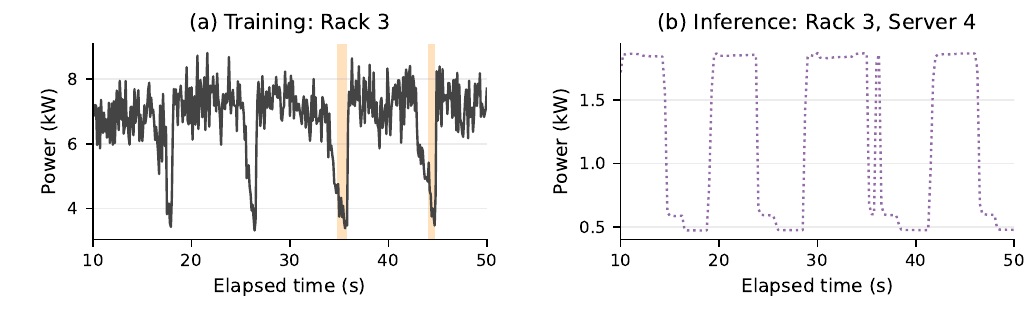}
  \caption{Measured GPU power profiles from 10 to 50~s.
    (a) Rack-level power during training; the shaded orange regions mark
    all-reduce communication intervals, during which GPU computation
    pauses while workers exchange and aggregate their updates, causing
    the deep power drops.
    (b) Server~4 power in Rack~3 during inference.}
    \label{fig:rack3_power_profiles}
\end{figure}

Together, prefill and decode dynamics, continuous batching, and the
request arrival pattern produce stochastic patterns in GPU utilization and
power demand, as shown in the zoomed trace in Fig.~\ref{fig:rack3_power_profiles}(b). While requests are being served, power remains at a high level, with small variations as sequences enter and leave the batch. When all active requests complete before the next one arrives, the batch empties and the server falls to near-idle power until new requests trigger the next burst of prefill. Because racks differ in hardware and model configuration and receive requests asynchronously, these fluctuations vary in magnitude and timing and are weakly correlated across racks.
Fig.~\ref{fig:inference_server_rack_row_power} illustrates how the
measured server-level power is aggregated at the rack and row levels.

\textit{LLM training:} During training, GPUs execute forward and backward
passes to compute gradients and update their local model parameters,
and then synchronize these updates across workers through all-reduce
communication. In low-communication frameworks such as
DiLoCo~\cite{douillard2024diloco}, workers perform many local
optimization steps between periodic synchronization steps. During
computation, each GPU operates close to its thermal design power (TDP),
 whereas during communication its power drops toward idle, as GPU
computation pauses while workers exchange and aggregate their
updates~\cite{choukse2025power},
as shown in  Fig.~\ref{fig:rack3_power_profiles}(a).  Over the full trace, this pattern repeats
at every synchronization step,  deep power drops (Fig.~\ref{fig:lasso_decomposition}(b)).  Because all workers synchronize at the same
instants, these transitions are strongly correlated across GPUs and racks,
producing large, repeated power swings. Training therefore represents
synchronized fluctuations. Together, the synchronized swings of training and the
heterogeneous, irregular fluctuations of inference create fast
grid-facing ramps that neither computing-side control nor a single
storage device can handle efficiently, motivating a workload-aware HESS
controller.

\subsection{Aggregate Demand and HESS Model}
\label{sec:HESS-model}
Let $P_{\mathrm{dc}}[k]$ denote the demand (kW) in the time scale $k$, with
the sampling interval $\Delta t$ (s). For a row of $N_{\mathrm{rack}}$ racks,
$r \in \mathcal{R} = \{1,\dots,N_{\mathrm{rack}}\}$, the aggregate demand is
\begin{equation}
P_{\mathrm{row}}[k]=\sum_{r\in\mathcal R}P_r[k],
\label{eq:row_power}
\end{equation}
where $P_r[k]$ denotes the demand of rack $r$. The same control
formulation applies at both the rack and row levels, with
$P_{\mathrm{dc}}[k] = P_r[k]$ for rack-level control and
$P_{\mathrm{dc}}[k] = P_{\mathrm{row}}[k]$ for row-level control.

A HESS, comprising a battery
($b$) and a supercapacitor ($s$), could be configured for addressing demand fluctuations. This is promising because the battery's high energy density suits the sustained power shifts of AI workloads, while the SC's high power
density suits their rapid sub-second fluctuations. For each device $d\in\{b,s\}$, the net power
exchange is
\begin{equation}
p_d[k]=p_d^{\mathrm{dis}}[k]-p_d^{\mathrm{ch}}[k],
\qquad d\in\{b,s\},
\label{eq:net}
\end{equation}
where $p_d^{\mathrm{ch}}[k]$ and $p_d^{\mathrm{dis}}[k]$
denote charging and discharging power, respectively.
Positive $p_d[k]$ corresponds to discharge. The resulting
grid demand is
\begin{equation}
P_{\mathrm{grid}}[k]=P_{\mathrm{dc}}[k]-p_b[k]-p_s[k].
\label{eq:grid}
\end{equation}

\begin{figure}[!t]
    \centering
    \includegraphics[width=\columnwidth]{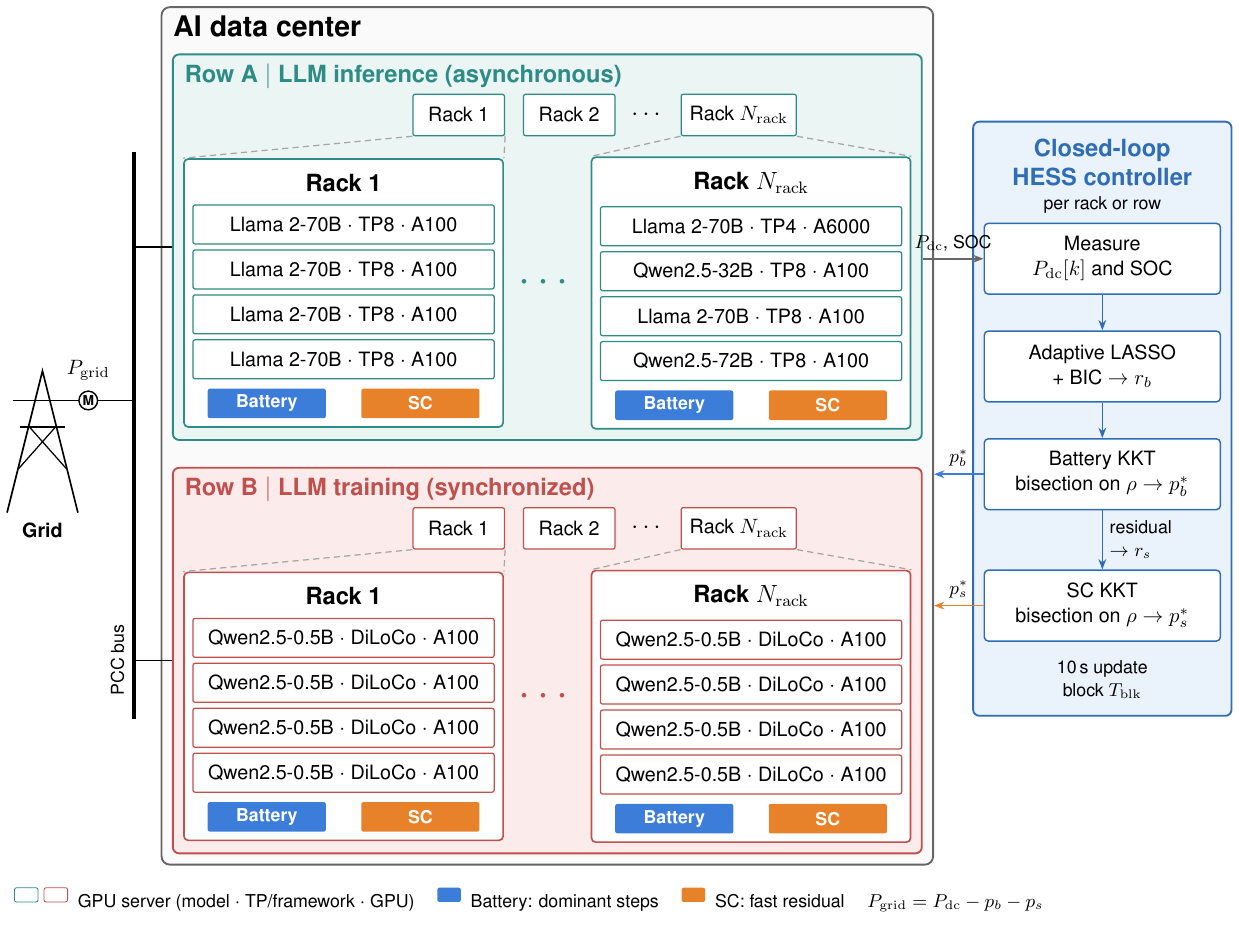}
   \caption{AI data center power and compute architecture: inference and training rows with rack-level
battery--SC storage and a closed-loop HESS controller.}
    \label{fig:architecture}
\end{figure}

Let $E_d[k]$ denote stored energy (kWh), $\Delta t_h=\Delta t/3600$,
and $\eta_d^{\mathrm{ch}}$ and $\eta_d^{\mathrm{dis}}$ denote
charging and discharging efficiencies. The device-level energy dynamics
are~\cite{diazcachinero2022microgrid}
\begin{equation}
E_d[k]=E_d[k-1]+\Delta t_h
\left(\eta_d^{\mathrm{ch}}p_d^{\mathrm{ch}}[k]
-\frac{p_d^{\mathrm{dis}}[k]}{\eta_d^{\mathrm{dis}}}\right).
\label{eq:dyn}
\end{equation}

Each device operates subject to energy, power, and ramp-rate
constraints~\cite{patel2020novel}:
\begin{subequations}
\begin{align}
&\underline E_d\le E_d[k]\le\overline E_d,\label{eq:soc}\\
&0\le p_d^{\mathrm{ch}}[k]\le\overline P_d^{\mathrm{ch}},
\quad
0\le p_d^{\mathrm{dis}}[k]\le\overline P_d^{\mathrm{dis}},
\label{eq:pbox}\\
&p_d^{\mathrm{ch}}[k]p_d^{\mathrm{dis}}[k]=0,
\label{eq:comp}\\
&|p_d[k]-p_d[k-1]|\le R_d\Delta t.
\label{eq:ramp}
\end{align}
\end{subequations}
The state of charge (SOC) is defined as
$\mathrm{SOC}_d[k]=E_d[k]/E_d^{\mathrm{cap}}$, where
$E_d^{\mathrm{cap}}$ is the rated energy capacity.
Accordingly, $\underline E_d=\mathrm{SOC}^{\min}_d
E_d^{\mathrm{cap}}$ and
$\overline E_d=\mathrm{SOC}^{\max}_dE_d^{\mathrm{cap}}$.
Here, $R_d$ denotes the maximum device ramp rate (kW/s),
and~\eqref{eq:comp} prevents simultaneous charging and
discharging.

The control objective is to mitigate grid-side power
fluctuations through coordinated battery--SC reference
tracking. Separate power references $r_b[k]$ and $r_s[k]$
are constructed from workload characteristics such that
the grid primarily experiences slowly varying demand.
The reference generation and control policy are developed
in the following subsections.

\section{Changepoint Detection and Optimal \\Ramp Control}
\label{sec:model2}

This section presents the proposed workload-aware ramp-rate control framework, covering the system model, the LASSO-based online detection of power changes, and the optimal control of hybrid storage. The overall architecture of the system is shown in Fig.~\ref{fig:architecture}.

\subsection{Adaptive LASSO-Based changepoint Detection}
\label{sec:lasso}

To allocate the power variations described in
Section~\ref{sec:HESS-model} between the battery and SC,  we design a LASSO-based changepoint detection~\cite{tibshirani1996regression, harchaoui2007catching,harchaoui2010multiple},
which promotes sparsity in power differences to isolate dominant
transitions from fast fluctuations. Consider $n$ consecutive power measurements $\bm P_{\mathrm{dc}}\in\mathbb R^n$. We model measurements with an underlying structure as
$\bm P_{\mathrm{dc}}=\bm u+\bm\varepsilon$, where $\bm u$
is a piecewise-constant signal and $\bm\varepsilon$ represents
residual fluctuations. Based on the fact that both AI training and inference workloads exhibit sparse power segments, we let $\bm X\in\mathbb R^{n\times n}$
denote a lower-triangular matrix of ones such that
$\bm u=\bm X\bm\beta$, where
$\beta_1=u_1$ and $\beta_i=u_i-u_{i-1}$ for $i\geq2$.
 The change points are obtained from
\begin{equation}
\hat{\bm\beta}(\lambda)=
\arg\min_{\bm\beta\in\mathbb R^n}
\frac{1}{2n}\|\bm P_{\mathrm{dc}}-\bm X\bm\beta\|_2^2
+\lambda\sum_{i=2}^{n}|\beta_i|,
\label{eq:lasso}
\end{equation}
where $\lambda$ controls the sparsity of the estimated transitions.
The initial coefficient is unpenalized because it represents the
baseline power level. This formulation is equivalent to
total-variation denoising which can be solved efficiently~\cite{vogel1996iterative}:
\begin{equation}
\hat{\bm u}(\lambda)=
\arg\min_{\bm u\in\mathbb R^n}
\frac{1}{2n}\|\bm P_{\mathrm{dc}}-\bm u\|_2^2
+\lambda\sum_{k=2}^{n}|u_k-u_{k-1}|.
\label{eq:tv}
\end{equation}

Candidate change points are identified as
$\hat{\mathcal S}(\lambda)=
\{i\geq2:|\hat\beta_i(\lambda)|>\delta_\beta\}$,
where $\delta_\beta$ is a numerical threshold.
To eliminate shrinkage bias, each detected segment is refitted
using its mean measured power, yielding $\tilde{\bm u}(\lambda)$.
Because the number of change points is unknown a priori and can vary
between windows, candidate values
of $\lambda$ are evaluated on a logarithmically spaced grid. In each window, the value that minimizes the
BIC~\cite{schwarz1978estimating} is selected, which balances the fit to
the measured power against the number of detected change points:
\begin{equation}
\mathrm{BIC}(\lambda)=
n\log\left(\frac{\mathrm{RSS}(\lambda)}{n}\right)
+\bigl(K(\lambda)+1\bigr)\log n,
\label{eq:bic}
\end{equation}
where $\mathrm{RSS}(\lambda) = \|\boldsymbol{P}_{\mathrm{dc}} -
\tilde{\boldsymbol{u}}(\lambda)\|_2^2$ is the residual sum of squares and
$K(\lambda) = |\hat{\mathcal{S}}(\lambda)|$ is the number of detected
change points. 
The final estimate is obtained using
$\lambda^\star=\arg\min_\lambda\mathrm{BIC}(\lambda)$.
\begin{figure}[!t]
    \centering

    \includegraphics[
        width=0.95\columnwidth
    ]{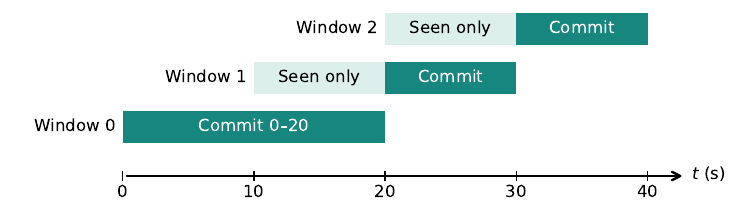}

    \caption{Online sliding-window LASSO implementation:
   sliding-window mechanism with 50\% overlap.}
    \label{fig:lasso_window}
\end{figure}

\textit{Adaptive sliding-window implementation:}
To capture localized transitions and reduce computational overhead,
LASSO is applied independently to sliding windows of duration
$W=20$\,s, updated every $S=10$\,s with 50\% overlap,
as illustrated in Fig.~\ref{fig:lasso_window}. Parameters of the proposed method are listed in Table~\ref{tab:params}.
After the initial window, each update releases estimates for
the most recent $S$ seconds, using samples from earlier time
steps in the window as historical context. Previously released
estimates remain unchanged.

\begin{figure}[h]
    \centering
    \subfloat[Online LASSO decomposition.]{%
        \includegraphics[width=0.49\columnwidth]{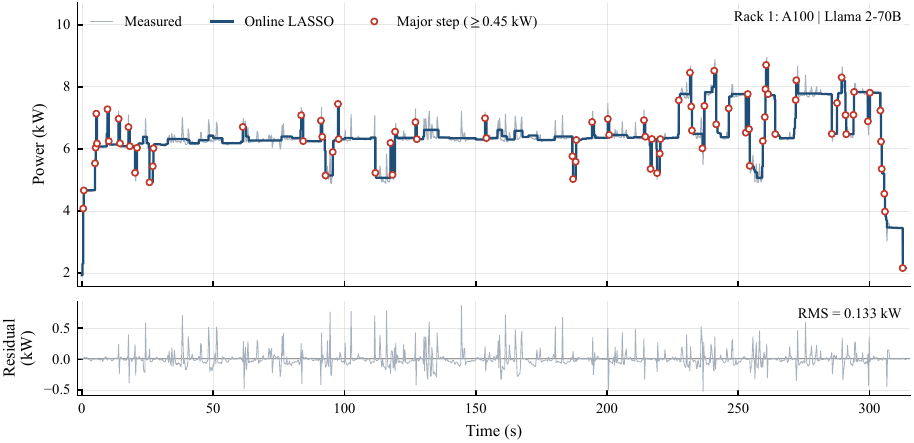}%
        \label{fig:lasso_rack}}%
    \hfill
    \subfloat[DiLoCo training.]{%
        \includegraphics[width=0.49\columnwidth]{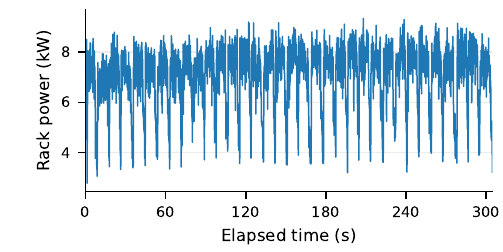}%
        \label{fig:diloco_power}}%
    \caption{Measured GPU power. (a) The upper plot shows measured
    power $P_{\mathrm{dc}}[k]$ and its online LASSO estimate
    $\tilde{u}[k]$ for Rack~1 (A100, Llama~2-70B). The lower plot
    shows the residual $r_s[k]=P_{\mathrm{dc}}[k]-\tilde{u}[k]$.
    (b) Rack power during alternating computation and communication
    phases of DiLoCo.}
    \label{fig:lasso_decomposition}
\end{figure}

\textit{Storage reference generation:} The storage references are
computed over fixed control blocks of duration $T_{\mathrm{blk}}$. In each block, the battery reference $r_b$
follows the power steps detected by LASSO, while the SC reference $r_s$
captures the remaining fast fluctuations
(Fig.~\ref{fig:lasso_decomposition}\subref{fig:lasso_rack}). As a result,
the grid sees only the slowly varying part of the demand.

\subsection{Optimal Tracking for Ramp Control}
\label{sec:ocp}

The online LASSO algorithm provides a power reference for each storage
device. Even when the reference is within the device's power limits at
every time step, sustained charging or discharging can drive its SOC beyond its bounds or leave it short of its terminal energy
target. Because power decisions affect future energy levels, we optimize
charging and discharging throughout the control block. The objective balances reference tracking
and power usage while enforcing the device's operational constraints and
terminal energy target. In a control block of $N$ time steps
($T_{\mathrm{blk}} = N\Delta t = 20\,\mathrm{s}$), the problem for
the device $d$ with reference $r[k] = r_d[k]$ is 
\begin{equation}
\begin{aligned}
\min_{p^{\mathrm{ch}},\,p^{\mathrm{dis}}}\;&
J=\sum_{k=1}^{N}\Big[
w_1\big(p^{\mathrm{dis}}[k]-p^{\mathrm{ch}}[k]-r[k]\big)^2\\
&\qquad
+w_2\big((p^{\mathrm{ch}}[k])^2
+(p^{\mathrm{dis}}[k])^2\big)
\Big]\\
\text{s.t.}\quad&
\eqref{eq:dyn}\text{--}\eqref{eq:ramp},
\quad k=1,\ldots,N,\\
&E[N]=E_{\mathrm T}.
\end{aligned}
\tag{P$_d$}\label{eq:P}
\end{equation}

Here, $J$ is the objective, $w_1$ and $w_2$ weight tracking and power usage,
$E[0]$ is the block's initial energy, and the terminal constraint returns the
device to its target $E_T=\mathrm{SOC}^{\mathrm{tgt}}E^{\mathrm{cap}}$ to
prevent inter-block drift. Constraint~\eqref{eq:comp} makes~\eqref{eq:P}
nonconvex.
\subsection{Closed-Form Optimal Control Policy Design}
\label{sec:kkt}

\subsubsection{KKT-Based Multiplier Characterization}
Solving $(\mathrm{P}_d)$ directly requires a binary variable per time step,
yielding an MIQP whose computation time grows rapidly with the block
length. Instead, we solve the dual
problem~\cite{boyd2004convex,cruise2019control,xu2020lagrangian}.
The energy dynamics provide the only coupling between time
steps. Dualizing this coupling separates the Lagrangian into
one subproblem per time step, each with a closed-form
minimizer. We find the multiplier by bisection, yielding
a solver-free policy with $\mathcal{O}(NM)$ complexity.  A partial Lagrangian dualizes the time-coupling constraints, namely
dynamics~\eqref{eq:dyn} ($\rho[k]$), SOC bounds ($\mu^{\pm}[k]\ge 0$), and the
terminal condition ($\nu$). The derivation applies to both devices, so the index $d$ is omitted for brevity and $r[k]$ denotes $r_b[k]$ or $r_s[k]$.
\begin{multline}
\mathcal L=
\sum_{k=1}^{N}
\ell_k\big(p^{\mathrm{ch}}[k],p^{\mathrm{dis}}[k]\big)\\
-\sum_{k=1}^{N}\rho[k] \Big(E[k]-E[k-1] -\Delta t_h\big(
\eta^{\mathrm{ch}}p^{\mathrm{ch}}[k]
-p^{\mathrm{dis}}[k]/\eta^{\mathrm{dis}}
\big)\Big)\\
+\sum_{k=1}^{N-1}
\Big(
\mu^+[k](E[k]-\overline E)
+\mu^-[k](\underline E-E[k])
\Big)
+\nu\big(E[N]-E_T\big),
\label{eq:lag}
\end{multline}
where $\ell_k$ denotes the stage cost in~\eqref{eq:P} and $\nu$ is the
multiplier of the terminal condition. The power limits~\eqref{eq:pbox},
complementarity~\eqref{eq:comp}, and ramp limit~\eqref{eq:ramp} are retained
as constraints on the feasible set and enforced by projection.

\begin{lemma}[Piecewise-Constant Energy Multiplier]
\label{lem:rho}
At any KKT point of~\eqref{eq:P},
$\rho[k+1]=\rho[k]-\mu^+[k]+\mu^-[k]$ for $k=1,\ldots,N-1$; hence $\rho$
changes only when an SOC bound is active.
\end{lemma}

\begin{proof}
Stationarity of~\eqref{eq:lag} in $E[k]$ and complementary slackness
($\mu^\pm[k]=0$ for inactive bounds)~\cite{cruise2014optimal}.
\end{proof}

\subsubsection{Closed-Form Charging and Discharging Policy}
\label{sec:closed_policy}

With the SOC bounds inactive, Lemma~\ref{lem:rho} gives $\rho[k]=\rho$, so the
Lagrangian~\eqref{eq:lag} decomposes into independent per-step problems. By the
complementarity~\eqref{eq:comp}, both powers can be expressed through the net power
$p[k]=p^{\mathrm{dis}}[k]-p^{\mathrm{ch}}[k]$, with $p^{\mathrm{dis}}[k]=[p[k]]^+$,
$p^{\mathrm{ch}}[k]=[-p[k]]^+$, and $[x]^+=\max(x,0)$. The energy withdrawn per
sampling interval is
\begin{equation}
\varphi(p)=\Delta t_h\big([p]^+/\eta^{\mathrm{dis}}-\eta^{\mathrm{ch}}[-p]^+\big),
\label{eq:phi}
\end{equation}
so that $E[N]=E[0]-\sum_{k=1}^{N}\varphi(p[k])$, and the per-step Lagrangian over
$\mathcal I=[-\overline P^{\mathrm{ch}},\overline P^{\mathrm{dis}}]$ is
\begin{equation}
f_k(p;\rho)=w_1(p-r[k])^2+w_2p^2-\rho\,\varphi(p).
\label{eq:fk}
\end{equation}

\begin{proposition}[Closed-Form Control Policy]
\label{prop:closed}
For a given $\rho$, the global minimizer of~\eqref{eq:fk} over $\mathcal I$ is
\begin{equation}
p^\star[k]\in\underset{p\in\{p^{\mathrm{dis}\star}[k],\,-p^{\mathrm{ch}\star}[k]\}}
{\arg\min}f_k(p;\rho),
\label{eq:branch_select}
\end{equation}
where
\begin{align}
p^{\mathrm{dis}\star}[k]&=\Pi_{[0,\overline P^{\mathrm{dis}}]}
\left(\frac{2w_1r[k]+\rho\Delta t_h/\eta^{\mathrm{dis}}}{2(w_1+w_2)}\right),
\label{eq:pdis}\\
p^{\mathrm{ch}\star}[k]&=\Pi_{[0,\overline P^{\mathrm{ch}}]}
\left(\frac{-2w_1r[k]-\rho\Delta t_h\eta^{\mathrm{ch}}}{2(w_1+w_2)}\right),
\label{eq:pch}
\end{align}
and $\Pi$ denotes projection onto the given interval. The resulting powers
satisfy~\eqref{eq:comp}.
\end{proposition}

\begin{proof}
For $p\ge0$, $\varphi(p)=\Delta t_h p/\eta^{\mathrm{dis}}$, and $f_k$ is a strictly
convex quadratic for $w_1+w_2>0$; projecting its stationary point onto
$[0,\overline P^{\mathrm{dis}}]$ gives~\eqref{eq:pdis}. For
$p=-p^{\mathrm{ch}}\le0$, $\varphi=-\Delta t_h\eta^{\mathrm{ch}}p^{\mathrm{ch}}$,
and the same steps give~\eqref{eq:pch}. Since $\mathcal I$ is the union of the two
branches, the better branch minimizer is the global minimizer, and applying only
that mode satisfies~\eqref{eq:comp}.
\end{proof}

\textit{Remark 1:} Proposition~\ref{prop:closed} implies that the optimal power at each timestamp is an explicit function of the current reference $r[k]$ and the scalar $\rho$, so it is evaluated in constant time without a solver, and mutually exclusive charging and discharging is enforced by
branch selection rather than binary variables. The policy is also
interpretable: $w_2$ scales down the tracked reference to limit power
usage, while $\rho$ acts as a price on stored energy that shifts
operation toward charging or discharging to meet the terminal target.

\subsubsection{Global Optimality}
\label{sec:global_opt}

Let $p^\star[k;\rho]$ be the minimizer from Proposition~\ref{prop:closed}, with
energy trajectory
\begin{equation}
E^\star[k;\rho]=E[0]-\sum_{i=1}^{k}\varphi(p^\star[i;\rho]).
\label{eq:energy_trajectory}
\end{equation}

\begin{theorem}[Global Optimality]
\label{thm:opt}
If there exists $\rho^\star$ such that $E^\star[N;\rho^\star]=E_{\mathrm T}$ and
$E^\star[k;\rho^\star]$ satisfies~\eqref{eq:soc} for all $k$, then
$\{p^\star[k;\rho^\star]\}_{k=1}^{N}$ is a global minimizer of~\eqref{eq:P}.
\end{theorem}

\begin{proof}
Any feasible sequence satisfies $\sum_{k}\varphi(p[k])=E[0]-E_{\mathrm T}$, so
\begin{align}
J(p)&=\textstyle\sum_{k}f_k(p[k];\rho^\star)+\rho^\star(E[0]-E_{\mathrm T})
\nonumber\\
&\ge\textstyle\sum_{k}f_k(p^\star[k;\rho^\star];\rho^\star)
+\rho^\star(E[0]-E_{\mathrm T})=J(p^\star),
\nonumber
\end{align}
by Proposition~\ref{prop:closed}. Since $p^\star$ also satisfies all constraints of
\eqref{eq:P}, it is feasible and globally optimal.
\end{proof}

Theorem~\ref{thm:opt} thus gives a condition for global optimality
despite the nonconvex complementarity constraint. It holds when the terminal energy
condition is met exactly and the SOC bounds are respected.

\subsubsection{Multiplier Search and SOC Feasibility}
\label{sec:multiplier_search}

The multiplier $\rho$ is chosen as the root of the terminal residual
\begin{equation}
g(\rho)=E^\star[N;\rho]-E_{\mathrm T},
\label{eq:terminal_residual}
\end{equation}
where $E^\star[N;\rho]$ results from applying Proposition~\ref{prop:closed} over
the block.

\begin{lemma}[Monotonicity of Terminal Energy]
\label{thm:mono}
If $\rho_1<\rho_2$, then $p^\star[k;\rho_1]\le p^\star[k;\rho_2]$ for all $k$, so
$g$ is nonincreasing. Moreover, $g$ is continuous for $\rho\le0$.
\end{lemma}

\begin{proof}
Adding $f_k(p_1;\rho_1)\le f_k(p_2;\rho_1)$ and $f_k(p_2;\rho_2)\le f_k(p_1;\rho_2)$
gives $(\rho_2-\rho_1)\big(\varphi(p_2)-\varphi(p_1)\big)\ge0$, and since $\varphi$
is strictly increasing, $p_2\ge p_1$. For $\rho\le0$, $-\rho\varphi$ is convex, so
$f_k$ is strictly convex and its unique minimizer is continuous in $\rho$.
\end{proof}
Lemma~\ref{thm:mono} guarantees that $g$ crosses zero at most once, so
bisection reliably finds $\rho^\star$ without a general nonconvex search.

Since $1/\eta^{\mathrm{dis}}>\eta^{\mathrm{ch}}$, tracking a reference at
$\rho=0$ depletes the stored energy, so $g(0)\le0$ and, by Lemma~\ref{thm:mono},
$\rho^\star\le0$, where $g$ is continuous. Bisection is applied on
$[\rho_{\mathrm{lo}},0]$, decreasing $\rho_{\mathrm{lo}}$ until
$g(\rho_{\mathrm{lo}})\ge0$, and stops when $|g(\rho)|\le\epsilon_E E^{\mathrm{cap}}$
or the iteration limit is reached. If $g(0)>0$, the search is applied on $\rho>0$,
and the multiplier with the smallest $|g|$ is kept in case of a discontinuity.

To enforce the SOC bounds, each $p^\star[k]$ is projected onto
$\mathcal I_k=\mathcal I\cap[p_{\min}[k],p_{\max}[k]]$, with
\begin{equation}
p_{\min}[k]=-\frac{\overline E-E[k-1]}{\eta^{\mathrm{ch}}\Delta t_h},\quad
p_{\max}[k]=\frac{\eta^{\mathrm{dis}}(E[k-1]-\underline E)}{\Delta t_h}.
\label{eq:soc_headroom}
\end{equation}
When the unprojected policy stays within the SOC bounds, this projection is inactive
and the optimality of Theorem~\ref{thm:opt} is preserved. Each evaluation of $g$ costs $\mathcal O(N)$, so $M$ bisection iterations cost $\mathcal O(NM)$, whereas MIQP introduces $N$ binary variables and requires
exponential time in the worst case.
The complete procedure is
summarized in Algorithm~\ref{alg:hess} in Appendix~\ref{app:algorithm}.

\subsection{Storage Sizing}
\label{sec:sizing}
In this work, each energy storage device is sized based on its power
reference~\cite{bitaraf2015sizing}. The power rating is set by the peak reference with margin $\kappa_P$, and the battery energy by a maximum C-rate $C_{\max}$. The SC energy is set by the largest energy excursion of its reference margin $\kappa_E$,  and a minimum autonomy $\tau_{\min}$ at rated power. The ramp limit is $R_d=\overline{P}_d/T^{\mathrm{fs}}_d$, where $T^{\mathrm{fs}}_d$ is the time to reach full power.


\begin{table}[t]
\centering
\caption{Parameters of the Proposed Method}
\label{tab:params}
\setlength{\tabcolsep}{3pt}
\footnotesize
\begin{tabular}{@{}llr@{}}
\toprule
Symbol & Description & Value\\
\midrule
$W$, $S$ & LASSO window, update step & 20\,s, 10\,s\\
$\delta_\beta$ & Support threshold & $10^{-4}$\\
$\gamma$ & Major-step fraction of peak & 0.05\\
$T_{\mathrm{blk}}$ & Control block & 20\,s\\
$\eta^{\mathrm{ch}}_d,\eta^{\mathrm{dis}}_d$ & Battery, SC efficiency & 0.97, 0.98\\
$\mathrm{SOC}_b$ & Battery window (target) & 20--90\% (55\%)\\
$\mathrm{SOC}_s$ & SC window (target) & 50--90\% (70\%)\\
$\kappa_P$, $\kappa_E$ & Power, energy margins & 1.2, 1.5\\
$C_{\max}$, $\tau_{\min}$ & Battery C-rate, SC min.\ autonomy & 10\,h$^{-1}$, 1\,s\\
$T^{\mathrm{fs}}_b$, $T^{\mathrm{fs}}_s$ & Time to full-scale ramp & 2\,s, 0.1\,s\\
$\epsilon_E$ & Terminal tolerance ($\times E^{\mathrm{cap}}$) & $1.25\times10^{-8}$\\
--- & Max.\ bisection iterations & 80\\
\bottomrule
\end{tabular}
\end{table}

\section{SIMULATION RESULTS}
\label{sec:results}

\subsection{Evaluation Setup}
\label{subsec:simulation_setup}

The proposed control method is evaluated on both practical AI inference and training workloads described in Section~\ref{sec:model}, which represent asynchronous
and synchronized power fluctuations, respectively. 

\textit{ AI Inference scenario:} Inference power is measured from five GPU
racks. Each rack contains four 8-GPU servers, consistent with the four-system
rack density recommended in NVIDIA's DGX SuperPOD data center
design~\cite{nvidia2023dgxdesign, nvidia2023dgxra}, and the racks differ in the GPU types and models served, as summarized in Table~\ref{tab:racks}. 
Each server runs one vLLM instance, with
the tensor-parallel (TP) size determined by its GPU configuration. Inference
requests are drawn from the ShareGPT dataset~\cite{sharegpt2023} and
generated according to a Poisson arrival process, with mean request rates
varying across servers. For example, Server~1 in Rack~1 serves
Llama~2-70B on eight A100 GPUs at mean arrival rates of 0.25, 0.5, and
1~request/s.

Importantly, these heterogeneous rack configurations and
asynchronous request arrivals produce power fluctuations that differ in
magnitude, frequency, and timing across racks, which mimics realistic AI data centers' grid impacts. So the evaluation tests the controller under diverse fluctuation patterns rather than a single representative profile.
Fig.~\ref{fig:inference_server_rack_row_power} shows the measured
server-level GPU power traces for each rack, together with the aggregate
rack- and row-level power.

\textit{AI Training scenario:} Training power is measured on one server with
eight NVIDIA A100 GPUs while training Qwen2.5-0.5B~\cite{yang2024qwen25}
with DiLoCo~\cite{douillard2024diloco}, using data from
FineWeb-Edu.
Since DiLoCo workers synchronize at
the same instants, the rack-level trace is obtained by aggregating four copies of the measured server trace, consistent with the four-server rack configuration. This rack trace is then replicated across five racks to represent a synchronized deployment, providing a controlled test under synchronized fluctuations.

\textit{Storage sizing:} Using the sizing rule in Section~\ref{sec:sizing},
each HESS is sized from the measured rack- and row-level traces. The battery is sized for a 10C rate (full discharge in 6~min at rated
power), 
and the SC sustains rated power for 3.5--6.3~s. Table~\ref{tab:sizing_max} lists the resulting values. Compared with the sum of the five per-rack designs, a single row-level
HESS saves 6.40~kW and 0.64~kWh of battery capacity and 5.80~kW and
5.65~Wh of SC capacity.

\begin{table}[!t]
\centering
\footnotesize
\caption{Inference rack configurations. Each rack has four servers with 4/8 GPUs, with variation of mean arrival rates at 0.25, 0.5,  and 1~req/s.}
\label{tab:racks}
\setlength{\tabcolsep}{3pt}
\renewcommand{\arraystretch}{1.1}
\begin{tabular*}{\columnwidth}{@{}c@{\extracolsep{\fill}}lll@{}}
\toprule
Rack & GPU types & TP & Models served (vLLM) \\
\midrule
1 & A100        & 8    & Llama 2-70B \\
2 & A100        & 8    & Qwen2.5-72B \\
3 & A6000, A100 & 4    & Qwen2.5-32B (A6000), Llama 2-70B (A100) \\
4 & A100        & 8    & Qwen2.5-32B, Llama 2-70B \\
5 & A100, A6000 & 8, 4 & Llama 2-70B (A100), Qwen2.5-72B (A6000) \\
\bottomrule
\end{tabular*}
\end{table}

\textit{Controllers and metrics:} 
Three control configurations are evaluated: (i) battery-only control,
(ii) the proposed closed-form battery--SC policy, and (iii) MIQP-based
battery--SC control as an optimization baseline.
All controllers are implemented in Python, with the
MIQP formulated in CVXPY and solved using
ECOS\_BB~\cite{ecos_bb}. Performance is evaluated using the mean and 95th-percentile (P95) grid-power
ramp rates and their reductions relative to the uncontrolled demand, together
with battery degradation based on the semi-empirical aging model and the computation time per control block~\cite{xu2018}.
\begin{figure}[h]
\centering \includegraphics[width=0.49\textwidth]{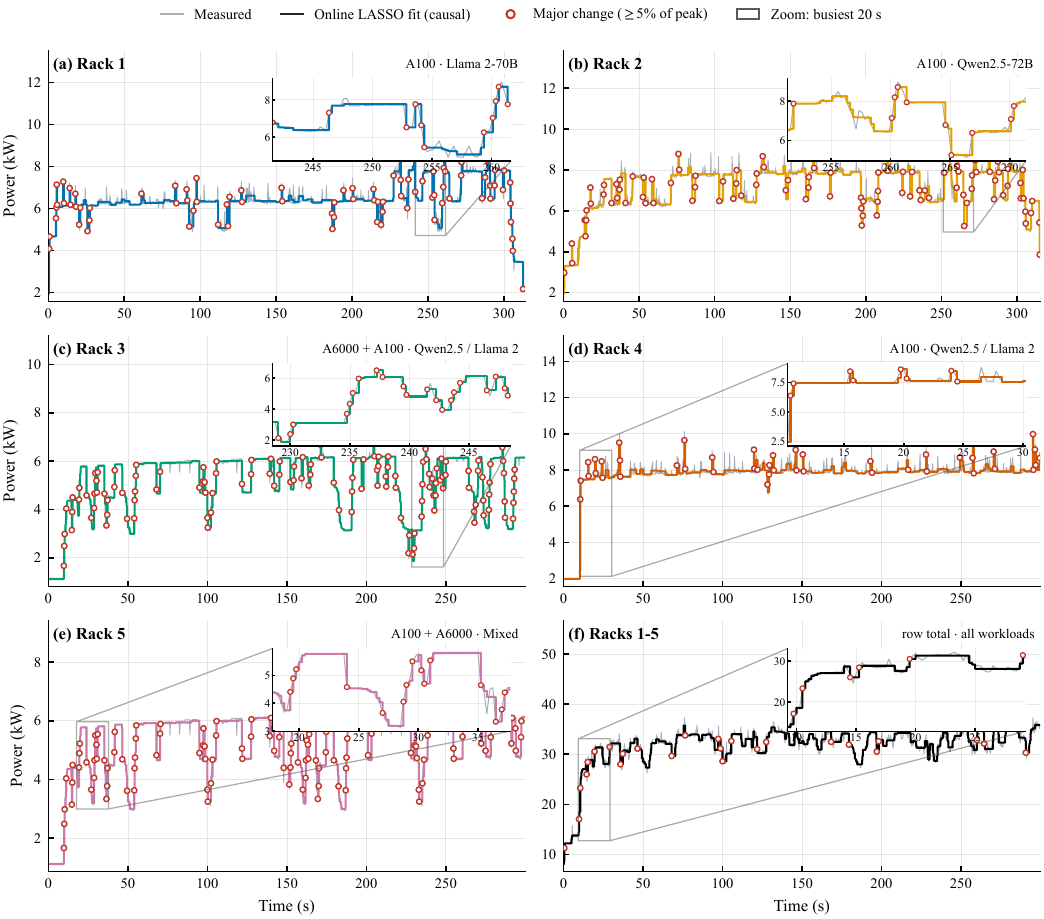}%
  \label{fig:lasso_inf}
\caption{Measured power and adaptive LASSO  for Racks 1--5 and the row
total:  Circles mark major steps
($\geq$5\% of the trace peak). Insets show zoomed-in views of
the 20\,s intervals with the highest power fluctuation activity
(indicated by boxes). }
\label{fig:zoom_lasso}
\end{figure}
\begin{table}[t!]
\centering
\footnotesize
\caption{HESS sizing: largest per-rack requirement and row-level requirement.}
\label{tab:sizing_max}
\setlength{\tabcolsep}{3pt}
\renewcommand{\arraystretch}{1.15}
\begin{tabular*}{\columnwidth}{@{}l@{\extracolsep{\fill}}rrrrrr@{}}
\toprule
 & \multicolumn{3}{c}{Battery} & \multicolumn{3}{c}{Supercapacitor} \\
\cmidrule(lr){2-4}\cmidrule(l){5-7}
 & $P_b$ & $E_b$ & $R_b$ & $P_{sc}$ & $E_{sc}$ & $R_{sc}$ \\
Case & (kW) & (kWh) & (kW/s) & (kW) & (Wh) & (kW/s) \\
\midrule
Rack (max) & 4.80  & 0.478 & 2.40 & 3.90 & 4.46 & 39.0 \\
Row        & 14.35 & 1.433 & 7.18 & 6.35 & 8.48 & 63.5 \\
\bottomrule
\end{tabular*}
\end{table}

\subsection{Online LASSO Power Decomposition}
\label{subsec:lasso_results}
\begin{table}[!t]
\centering
\footnotesize
\caption{Grid-power ramp rate $|dP/dt|$ (kW/s) under the inference workload.
U: uncontrolled, B: battery only, H: battery + SC. $\Delta_\mathrm{B}$ and
$\Delta_\mathrm{H}$ give the reduction (\%) of B and H relative to U.}
\label{tab:ramp_inference}
\setlength{\tabcolsep}{2.5pt}
\renewcommand{\arraystretch}{1.1}
\begin{tabular}{lrrrrrrrrrr}
\toprule
 & \multicolumn{5}{c}{Mean} & \multicolumn{5}{c}{P95} \\
\cmidrule(lr){2-6}\cmidrule(lr){7-11}
Trace & U & B & H & $\Delta_\mathrm{B}$ & $\Delta_\mathrm{H}$
      & U & B & H & $\Delta_\mathrm{B}$ & $\Delta_\mathrm{H}$ \\
\midrule
R1  & 0.56 & 0.42 & \textbf{0.12} & 25.0 & \textbf{79.4} & 2.93 & 2.10 & \textbf{0.49} & 28.4 & \textbf{83.3} \\
R2  & 0.64 & 0.54 & \textbf{0.15} & 16.2 & \textbf{77.5} & 3.52 & 2.63 & \textbf{0.62} & 25.3 & \textbf{82.2} \\
R3  & 0.43 & 0.26 & \textbf{0.09} & 40.0 & \textbf{79.3} & 2.50 & 1.49 & \textbf{0.36} & 40.3 & \textbf{85.8} \\
R4  & 0.62 & 0.55 & \textbf{0.15} & 11.9 & \textbf{75.0} & 3.43 & 2.43 & \textbf{0.58} & 29.3 & \textbf{83.1} \\
R5  & 0.52 & 0.43 & \textbf{0.14} & 16.7 & \textbf{72.2} & 2.96 & 2.10 & \textbf{0.59} & 29.2 & \textbf{80.0} \\
\midrule
Row & 2.00 & 1.69 & \textbf{0.50} & 15.5 & \textbf{75.0} & 6.74 & 6.04 & \textbf{1.49} & 10.4 & \textbf{77.9} \\
\bottomrule
\end{tabular}
\end{table}

\begin{figure}[h]
  \centering
  \includegraphics[width=0.5\textwidth]{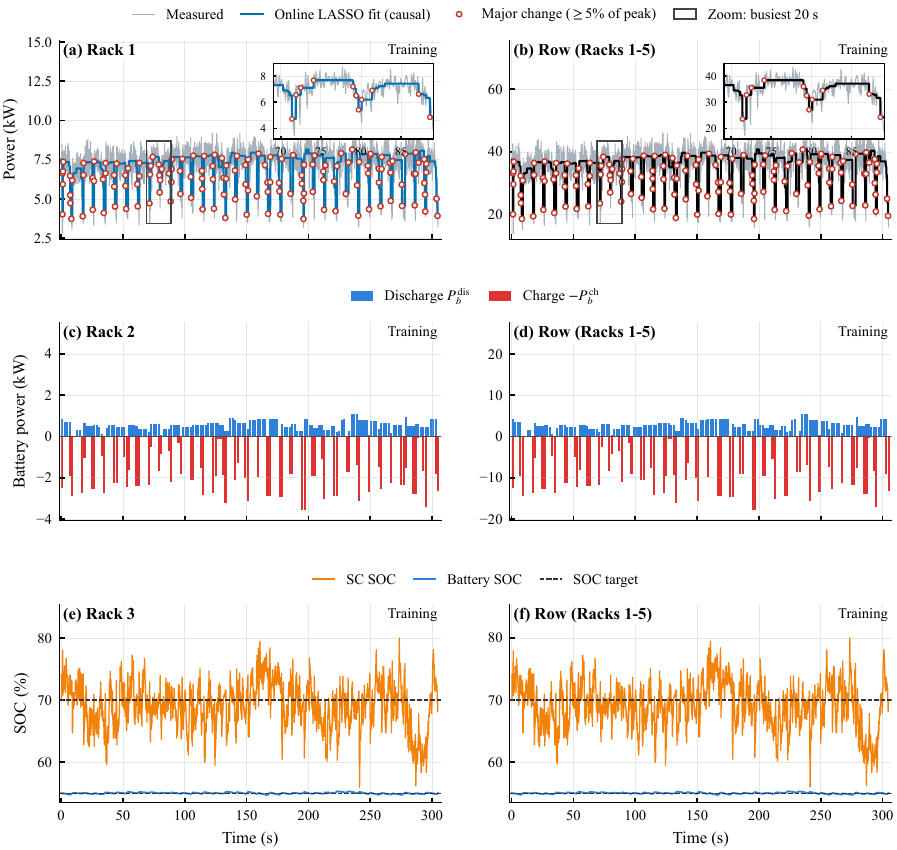}
   \caption{ Training workload: a representative rack and the row total
  (Racks~1--5). Because the training racks are built from the same measured server trace, they are identical, so one rack per stage is shown next to the row.
  (a),(b)~Measured power and the adaptive LASSO fit  for Rack~1 and the row.  Circles mark major level changes, and the inset enlarges the busiest 20\,s.
  (c),(d)~Battery power for Rack~2 and the row under the KKT policy. (e),(f)~Supercapacitor and battery state of charge for Rack~3 and the
  row; the dashed lines are the SOC targets.}
  \label{fig:training_3x2}
\end{figure}

Fig.~\ref{fig:zoom_lasso} and Fig.~\ref{fig:training_3x2}(a)--(b) compare the
measured power with the online LASSO fit for inference and training,
respectively. In training 
all racks follow the same periodic pattern: long high-power computation phases
interrupted by short communication drops, each producing two major steps. These drops
occur at the same instants in every rack, so the busiest 20\,s window coincides across
all traces and the row total inherits the full pattern of frequent, deep steps. In
inference Fig.~\ref{fig:zoom_lasso}, each rack exhibits a distinct sequence of power-level shifts, reflecting the heterogeneity of inference power profiles. Because these shifts are
not synchronized, they partly cancel in the row total, which is  smoother.
\begin{table}[!t]
\centering
\footnotesize
\caption{BIC-selected LASSO parameter $\lambda^\star$ (median over windows)
and mean computation time (s): LASSO per 20\,s window, including BIC-based
selection of $\lambda$, and KKT and MIQP per 20\,s control block.}
\label{tab:lambda_rho}
\setlength{\tabcolsep}{2.5pt}
\renewcommand{\arraystretch}{1.1}
\begin{tabular*}{\columnwidth}{@{}l@{\extracolsep{\fill}}rrrrrrrr@{}}
\toprule
 & \multicolumn{4}{c}{Training} & \multicolumn{4}{c}{Inference} \\
\cmidrule(lr){2-5}\cmidrule(l){6-9}
Trace & $\lambda^\star$ & LASSO & KKT & MIQP & $\lambda^\star$ & LASSO & KKT & MIQP \\
\midrule
Rack avg & 0.034 & 0.648 & 1.61 & 53.20 & 0.0084 & 0.036 & 1.16 & 61.50 \\
Row      & 0.169 & 0.556 & 1.68 & 51.17 & 0.042  & 0.034 & 0.67 & 57.30 \\
\bottomrule
\end{tabular*}
\end{table}

The regularization parameter $\lambda$ controls the sparsity of the optimized
LASSO solution. In each 20\,s window, $\lambda$ is chosen by minimizing the BIC.
For training, the selected values lie between 0.06 and 0.37 at the row level
(median 0.169), where larger values suppress brief communication-induced power
drops. For inference, the optimal values are smaller (median 0.042) and
exhibit greater variability across windows. The selected $\lambda^\star$ is
larger for training than for inference and grows from rack to row level with
the demand magnitude (Table~\ref{tab:lambda_rho}). Therefore, $\lambda$ is
selected adaptively for each window to accommodate workload-dependent and
temporal variations.
\begin{figure}[h]
\centering \includegraphics[width=0.49\textwidth]{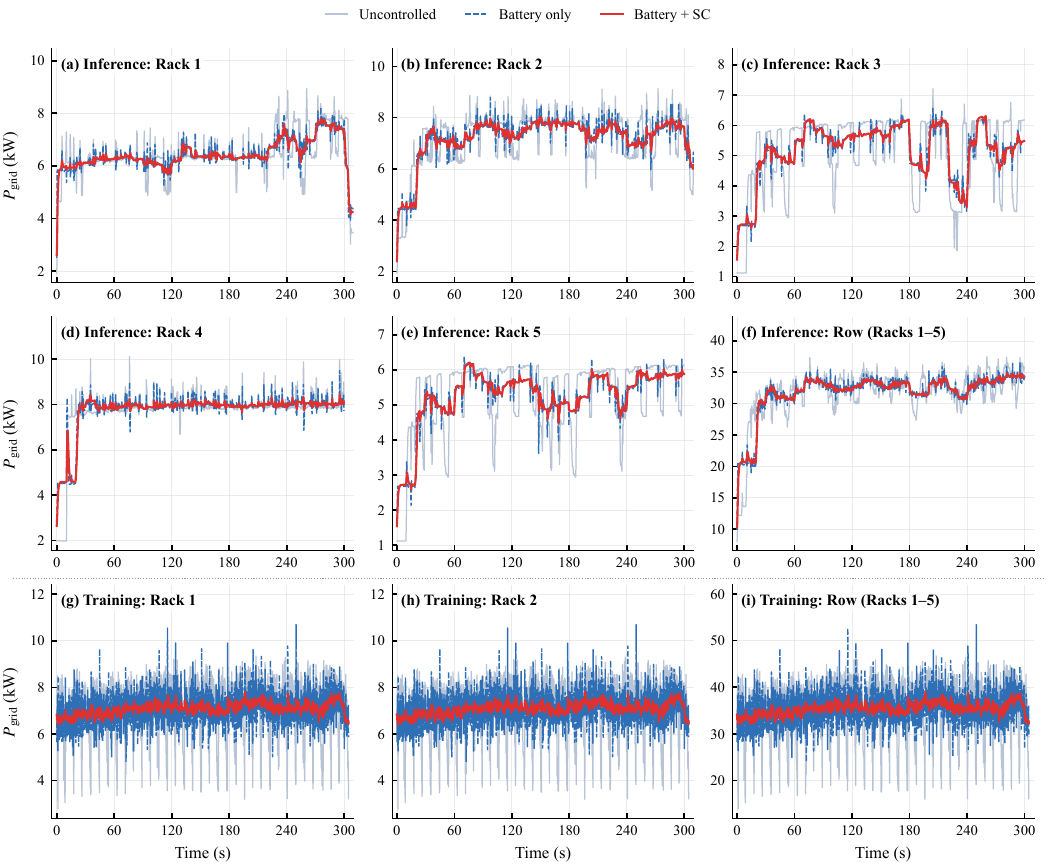}%
  \label{fig:grid_inf}
\caption{Grid power under uncontrolled, battery-only, and battery--SC control.
(a)--(e)~Inference, Racks~1--5; (f)~inference, Row (Racks~1--5).
(g),(h)~Training, Racks~1 and~2; (i)~training, Row (Racks~1--5).
Because training racks run synchronized and draw nearly identical profiles,
only two representative training racks are shown alongside the row.}
\label{fig:grid_power}
\end{figure}
A new trajectory is computed every 10\,s , the update step of the
sliding window, so each window must be solved
within that interval. As reported in Table~\ref{tab:lambda_rho}, the mean
LASSO solve time at the row level is 0.556\,s for training and 0.034\,s for
inference, and even the slowest window (2.26\,s) uses under 23\%
of the update interval. The LASSO decomposition thus completes well within
the update interval, leaving ample time for the storage controller.

Fig.~\ref{fig:grid_power} compares the grid power at rack and row level
under three cases: no storage (uncontrolled), battery only, and the cascaded
battery--SC controller. Panels (a)--(f) show inference and panels (g)--(i)
show training. The training racks are built from one measured server trace, so they are identical and represent a fully
synchronized deployment. For this reason,
Fig.~\ref{fig:grid_power}(g)--(h) shows only two representative racks,
next to the row in Fig.~\ref{fig:grid_power}(i). The uncontrolled
demand drops sharply at every communication phase. Because these drops are
synchronized across racks, they appear at full depth in the row. The battery removes the deep drops but cannot track the fast fluctuations around each level. Adding the SC removes these as well, leaving a narrow, nearly flat band around the mean demand. Since all racks behave almost identically, the battery alone reduces the mean and P95 ramp rates by only 3.7\% and 4.0\%, whereas battery--SC control reduces them by 91.5\% and 91.6\% at both the rack and row levels.

 Inference demand has a different structure  (Fig.~\ref{fig:grid_power}(a)--(f)). Each rack serves its own models and requests, so the profiles are no longer synchronized. They show rack-specific level shifts, short dips, and
fast fluctuations.  The controlled grid power follows these sustained level changes and removes the fluctuations around them. At the row level, uncorrelated rack fluctuations partially cancel, and storage removes the remaining fast variations. As shown in Table~\ref{tab:ramp_inference}, the battery alone reduces the mean and P95 ramp rates by 10--40\%, whereas battery--SC control reduces them by 72--86\%.

Overall, the battery handles slow variations in demand and the SC
suppresses fast fluctuations; together they smooth the grid power under
both workloads. Fig.~\ref{fig:training_3x2} shows how this works under
training, stage by stage. Because the racks are synchronized, one rack is
shown for each stage, next to the row total.

Figs.~\ref{fig:training_3x2}(c) and~(d) show the battery power as it
follows the LASSO reference. Because the
charging intervals are shorter, the charge power must be higher than the
discharge power to balance the energy within each control block, which
explains the asymmetry between the positive and negative bars.

As Figs.~\ref{fig:training_3x2}(e) and~(f) show, the battery SOC stays within a fraction of a percentage point of its target, since the battery handles only the slow, block-balanced demand. The SC absorbs the fast residual, so its SOC
oscillates continuously around its target, with the same pattern in every rack and in the row. Both devices remain well within their SOC limits, confirming that the sizing provides sufficient energy headroom.
Additional results for all training racks
are given in Appendix~\ref{app:results}.

\subsection{Comparison with the MIQP Baseline}
\label{subsec:miqp_comparison}
\begin{figure*}[!t]
\centering
\includegraphics[width=0.600\textwidth]{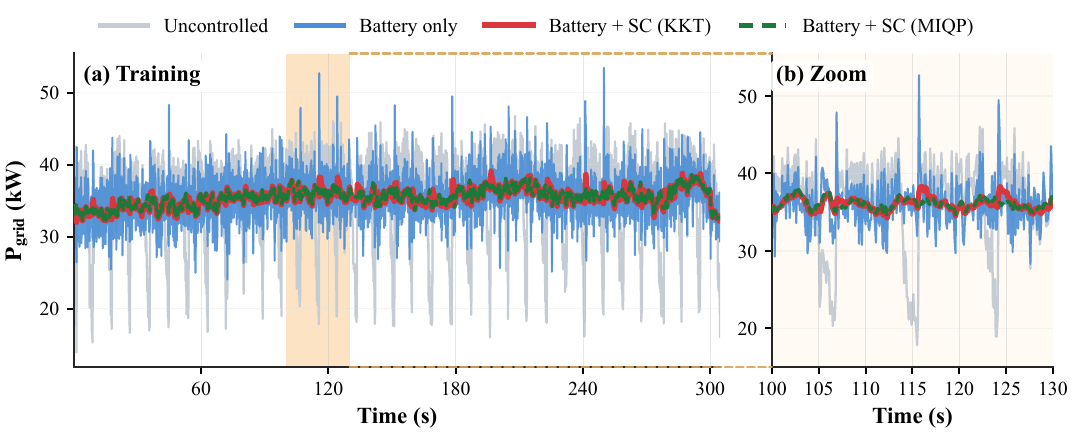}\hfill
\includegraphics[width=0.390\textwidth]{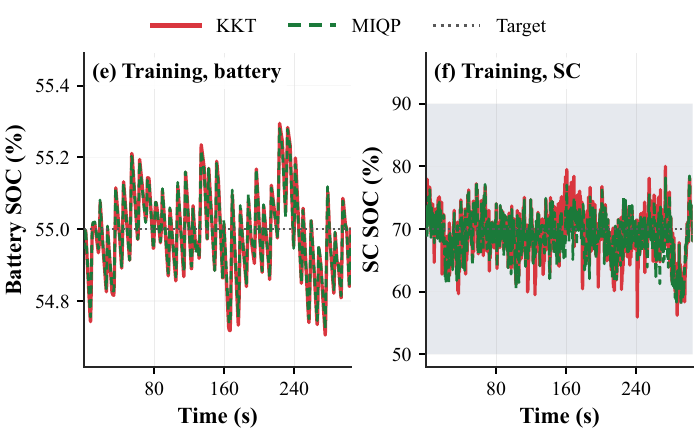}\\[4pt]
\includegraphics[width=0.600\textwidth]{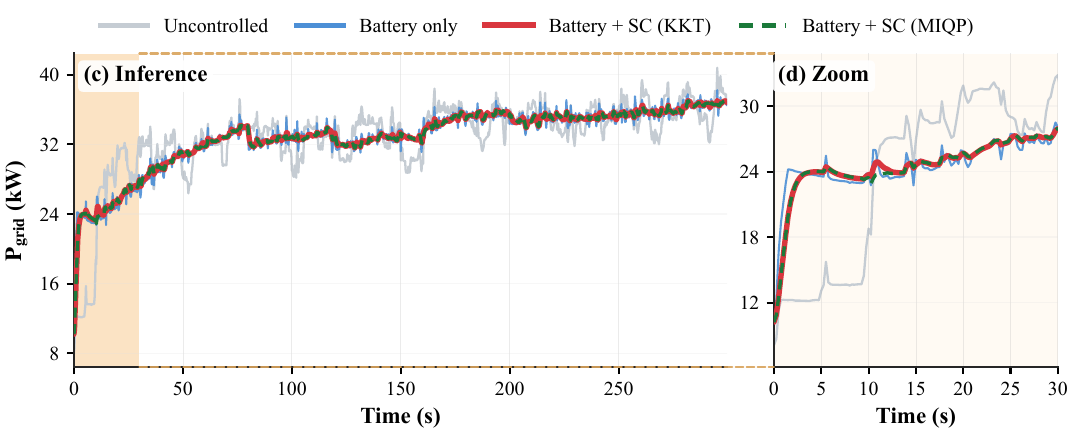}\hfill
\includegraphics[width=0.390\textwidth]{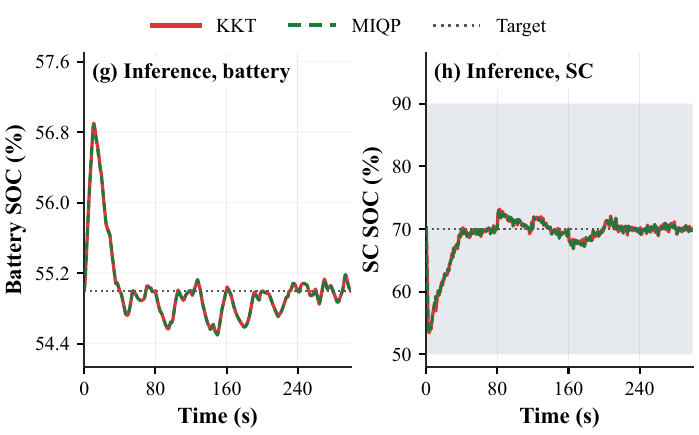}
\caption{Comparison of the KKT policy and the MIQP baseline at the row level.
Grid power under the (a) training and (c) inference workloads, with (b), (d)
zoomed views of the shaded intervals. Battery and SC SOC trajectories under the
(e), (f) training and (g), (h) inference workloads. Dotted lines indicate the SOC
targets, and shaded bands denote the allowable SC SOC range.}
\label{fig:kkt_miqp}
\end{figure*}
To evaluate the performance of the proposed KKT policy, we compare it
with an MIQP baseline over each 20\,s control block. The MIQP uses
binary variables to prevent simultaneous charging and discharging.
Both approaches use identical storage parameters, power references,
and terminal SOC constraints. Fig.~\ref{fig:kkt_miqp}(a) and Fig.~\ref{fig:kkt_miqp}(c) compare the grid power trajectories under
training and inference workloads. During training, battery-only control compensates for communication-induced power drops but leaves substantial fast fluctuations. With coordinated battery--SC control, both the KKT policy and MIQP baseline maintain grid power within a narrow band around the mean demand, with overlapping trajectories.
During inference, both controllers follow sustained demand changes
while effectively suppressing fast fluctuations. The zoomed intervals
further demonstrate the close agreement between the two approaches.
Fig.~\ref{fig:kkt_miqp}(e)-(h) shows nearly identical battery SOC trajectories among methods. The SC SOC trajectories also closely agree and remain within their allowable limits.  

Table~\ref{tab:lambda_rho} compares the mean computation time per control
block. The MIQP requires 51.17--61.50\,s per block on average, exceeding the
block length, so it cannot run in real time and serves only as an offline
reference. The KKT policy, in contrast, needs only 0.67--1.68\,s per block for
all traces and both workloads, since it only evaluates a closed-form update
and a scalar bisection. Overall, the KKT policy achieves performance
comparable to the MIQP in both grid power smoothing and storage operation,
making it a suitable choice for online operation. As shown next, the KKT
policy and the MIQP yield the same battery degradation.

\begin{figure}[h]
\centering
\includegraphics[width=\columnwidth]{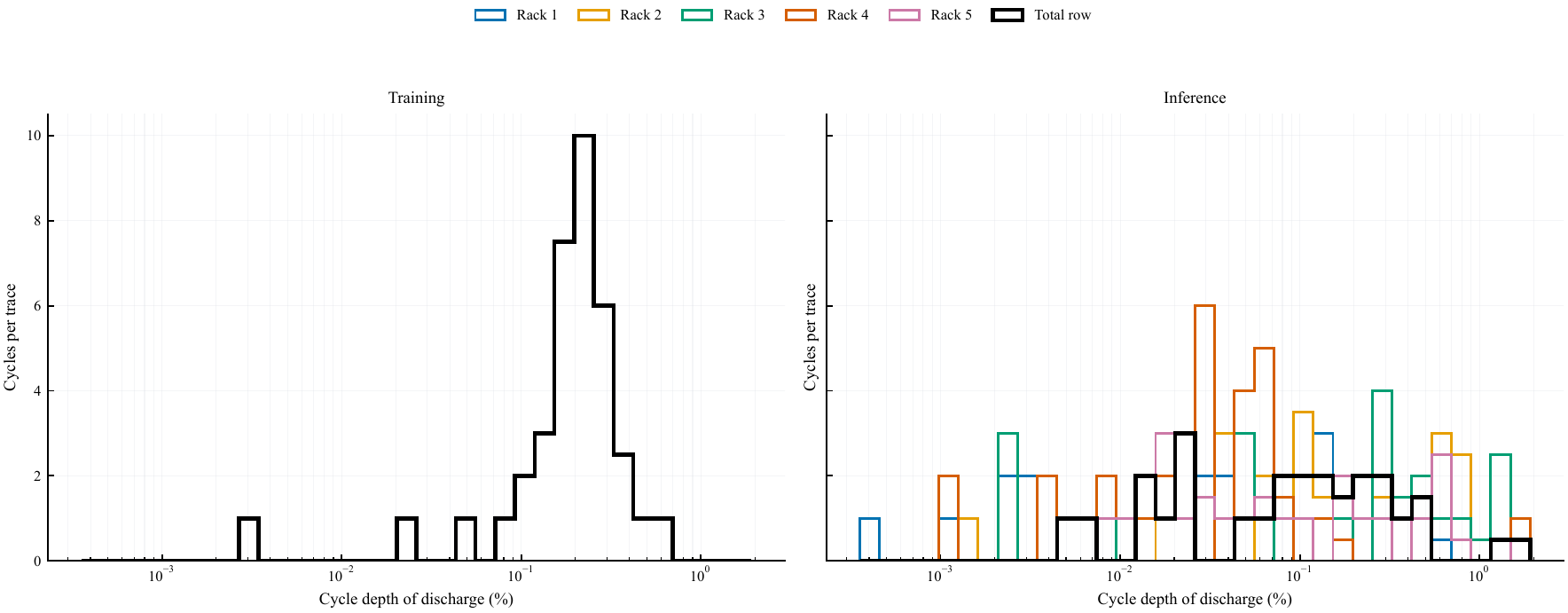}
\caption{Rainflow-counted DoD distributions under (left) training and (right)
inference. In training, all racks coincide with the row.}
\label{fig:dod}
\end{figure}
\subsection{Battery Degradation}
\label{subsec:degradation}

Once control actions are implemented, we also evaluate the battery degradation based on SOC trajectories. Rainflow counting decomposes each trajectory into cycles with depth of discharge (DoD)
$d_i=|\mathrm{SOC}_{\max,i}-\mathrm{SOC}_{\min,i}|$, mean SOC $\sigma_i$, and weight $n_i\in\{0.5,1\}$ for half and full cycles. Using the semi-empirical model~\cite{xu2018}, the total degradation stress is
\begin{equation}
f_d=\underbrace{\sum_i n_i\,S_\delta(d_i)\,S_\sigma(\sigma_i)\,S_T(T)}_{\text{cycling}}
   +\underbrace{k_t\,t\,S_\sigma(\bar{\sigma})\,S_T(T)}_{\text{calendar}},
\label{eq:deg_stress}
\end{equation}
where $S_\delta$, $S_\sigma$, and $S_T$ are the DoD, SOC, and temperature stress functions, $k_t=4.14\times10^{-10}\,\mathrm{s}^{-1}$ is the calendar aging coefficient, $t$ is the elapsed time, $\bar{\sigma}$ is the mean SOC, and the cell temperature is held at $T=25\,^\circ$C, so that $S_T(T)=1$. As shown in Fig.~\ref{fig:dod}, training produces regular, shallow cycles of nearly equal depth, whereas inference spans several orders of magnitude of DoD that differ across racks. Because these training cycles recur at every iteration, training accumulates almost twice the stress. Cycling contributes more than 97\% of the total stress, so calendar aging is negligible.

We compare a centralized battery at the row level with distributed batteries at
each rack. Under training, all racks follow the row trajectory, so both
configurations age identically. Under inference, the centralized battery
accumulates a stress of $7.09\times10^{-6}$, while the rack batteries range from
$5.25\times10^{-6}$ (Rack~4) to $1.05\times10^{-5}$ (Rack~3). A distributed battery
therefore ages about 8\% faster on average, and the deepest-cycling rack ages up to
48\% faster. Finally, the KKT policy and the MIQP baseline yield identical
lifetime and DoD in both workloads, so our proposed optimal control does not accelerate battery aging.

\section{Conclusion}
\label{sec:conclusion}

This paper addresses the operational and computational challenge of real-time power smoothing in AI data centers by proposing a fast hybrid energy storage control algorithm driven by an online LASSO-based reference. Tailored for handling sub-second power fluctuations at the rack and row levels, the
proposed method reduces the mean and 95th-percentile grid ramp rates by
91.5\% and 91.6\% under training and by 75.0\% and 77.9\% under
inference, whereas the battery alone achieves at most 15.5\% at the row level. The KKT
policy closely matches the MIQP baseline, with comparable battery
degradation, while requiring substantially less computation time, making
it suitable for real-time deployment. Future work will validate the framework
on measured multi-rack training traces and hardware-in-the-loop setups,
and incorporate degradation costs directly into the control objective.

\balance
\bibliographystyle{IEEEtran}
\bibliography{references}

\newpage
\appendices
\section{Additional Results}
\label{app:results}
\begin{figure}[H]
\centering
\includegraphics[width=0.4\textwidth]{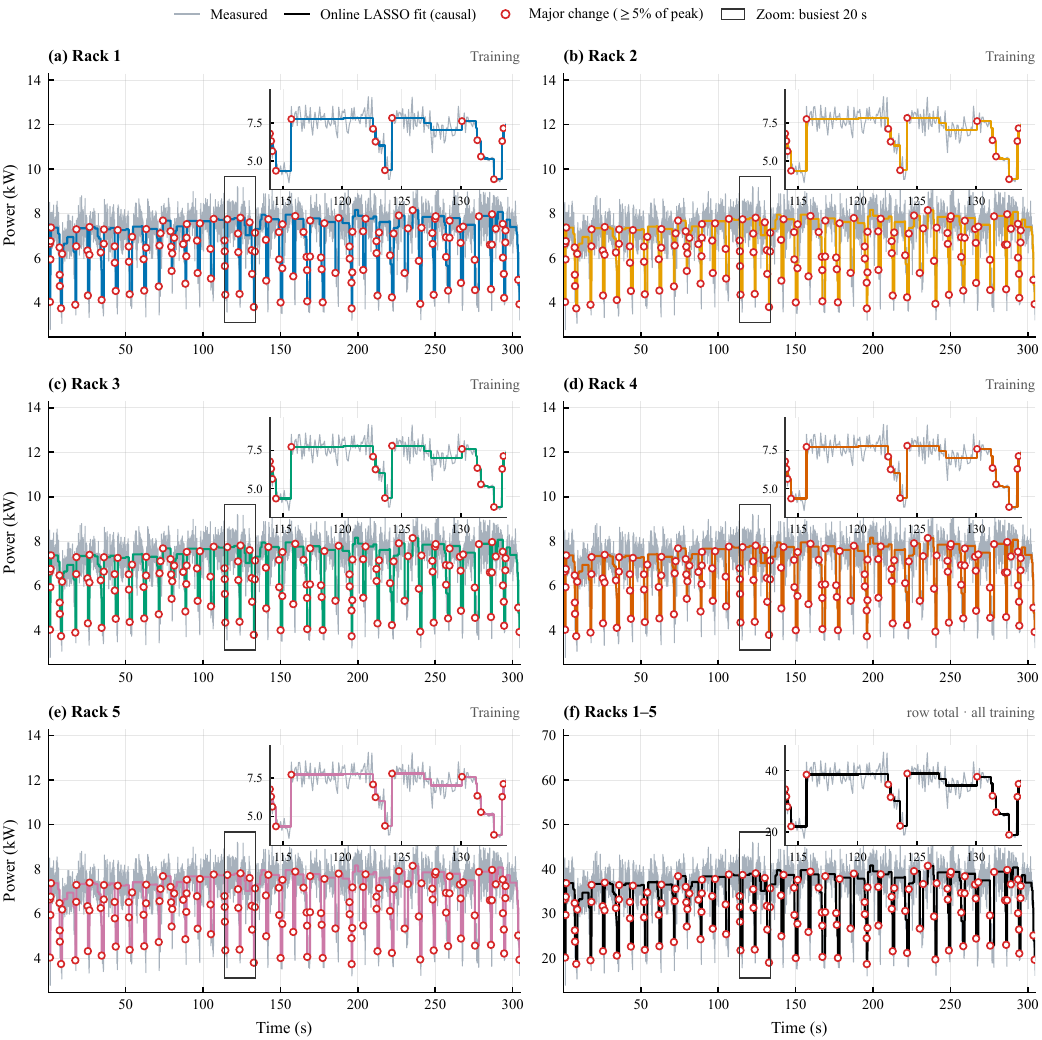}
\caption{Measured power and online LASSO fit during training for
Racks~1--5 and the row total. Circles mark major steps
($\geq 5\%$ of the trace peak). Insets magnify the boxed 20\,s
intervals with the highest power fluctuation activity.}
\label{fig:zoom_lassoA}
\end{figure}

Fig.~\ref{fig:zoom_lassoA} shows the online LASSO fit for all
five training racks and the row total. All racks follow the same
compute--communication pattern with transitions at the same times. The LASSO marks a major step at nearly every transition and
ignores the noise between them.

\begin{figure}[h]
\centering
\includegraphics[width=0.5\textwidth]{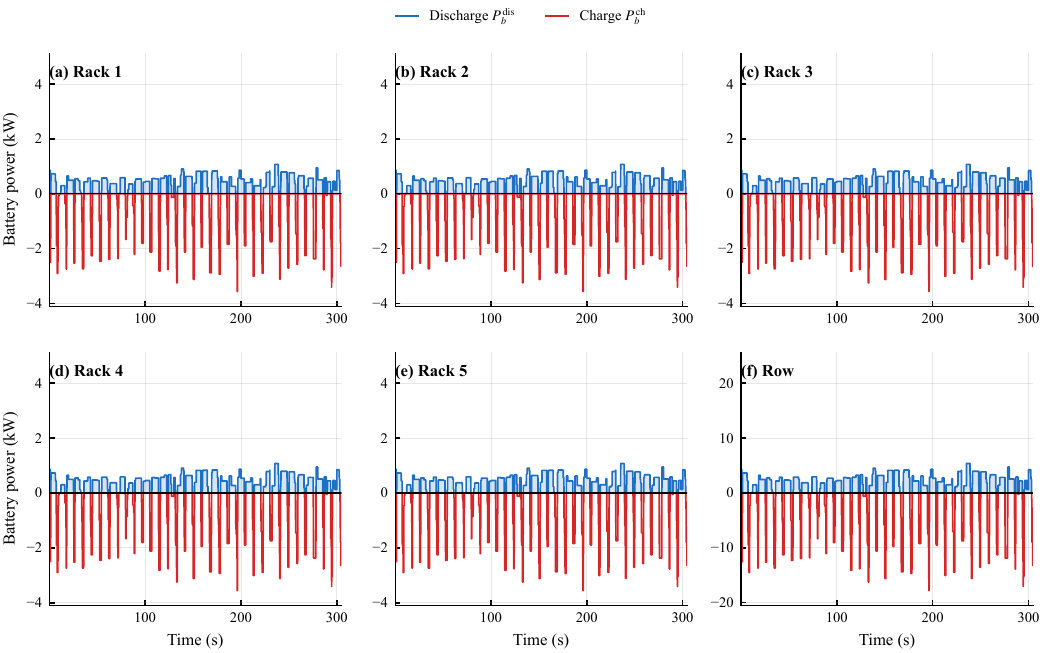}%
  \label{fig:bat_train}
\caption{Battery power under the training workload for Racks~1--5
(a)--(e) and the row (f): discharge ($P_b^{\mathrm{dis}}$, positive) and
charge ($P_b^{\mathrm{ch}}$, negative), shown as the largest value in each
2\,s interval.}

\label{fig:batt_power_racks_training}
\end{figure}

\begin{figure}[H]
\centering
\includegraphics[width=0.49\textwidth]{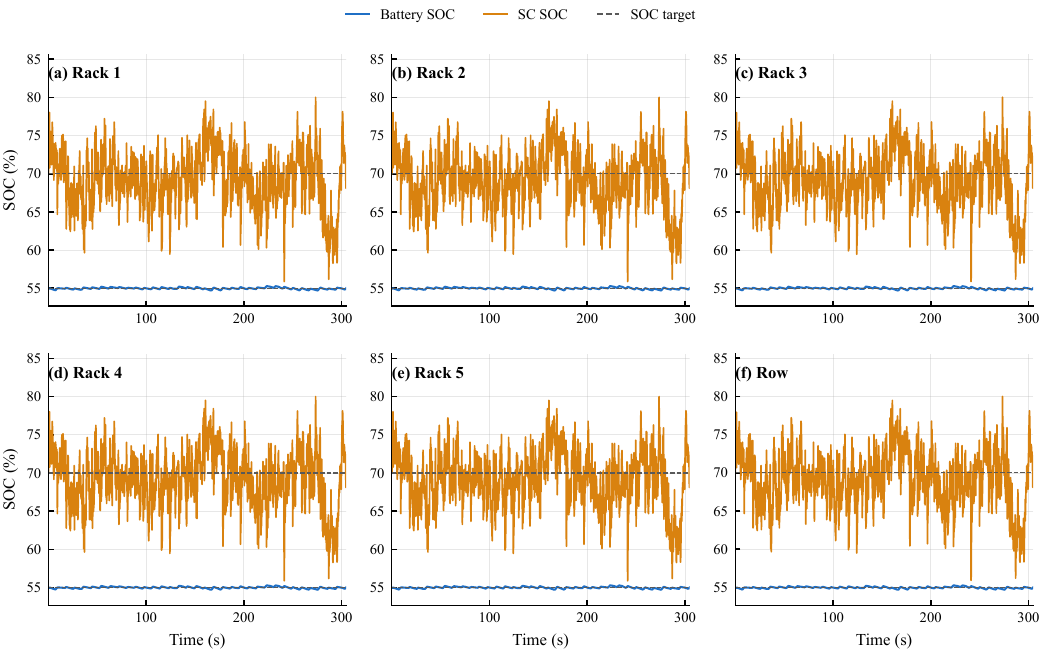}%
 
\caption{Battery and supercapacitor (SC) state of charge under the training
workload for Racks~1--5 (a)--(e) and the row (f). Dashed lines mark the SOC
targets.}

\label{fig:soc_racks_training}
\end{figure}

Figs.~\ref{fig:batt_power_racks_training} and~\ref{fig:soc_racks_training}
show the same behavior in every rack: low discharge during computation,
short charging pulses during communication, and only the differing amplitudes. The battery SOC stays near its 55\% target, the SC SOC moves around 70\%, and
both stay within their limits in every trace. This confirms that the
representative rack in Fig.~\ref{fig:training_3x2} is typical of all racks. 
\section{Algorithm of the Proposed Method}
\label{app:algorithm}
The algorithm~\ref{alg:hess} summarizes the complete workload-aware HESS control procedure, combining the LASSO-based reference generation of section~\ref{sec:lasso} with the closed-form policy of section~\ref{sec:kkt}.

\begin{algorithm}[H]
\caption{Workload-aware HESS control}
    \label{alg:hess}
    \begin{algorithmic}[1]
   \Require Measured demand $P_{\mathrm{dc}}[k]$; window $W$; update step $S$;
         block length $T_{\mathrm{blk}}$ ($N = T_{\mathrm{blk}}/\Delta t$); LASSO grid $\{\lambda\}$;
         storage parameters, terminal energy $E_{\mathrm{T}}$, tolerance $\epsilon_E$, and iteration limit $M$
  \Ensure  Battery and SC power commands $p_b^\star[k]$, $p_s^\star[k]$
  \Statex \textit{Stage 1: Adaptive LASSO decomposition (every $S$ seconds)}
  \State Collect the power measurements from the latest $W/\Delta t$ time steps into $\boldsymbol{P}_{\mathrm{dc}}$.
  \For{each $\lambda$ on a logarithmic grid}
    \State Solve the LASSO problem for $\hat{\boldsymbol{\beta}}(\lambda)$
  \State Detect change points $\hat{\mathcal{S}}(\lambda)$ and refit
         each segment  to obtain $\tilde{\boldsymbol{u}}(\lambda)$
  \State Compute $\mathrm{BIC}(\lambda)$
\EndFor 
\State $\lambda^\star \gets \arg\min_\lambda \mathrm{BIC}(\lambda)$;
       release $\tilde{u}[k]$ for the latest $S$ seconds
\Statex \textit{Stage 2: Storage references (each control block)}
\State Battery reference $r_b[k]$ from the detected power steps
\State SC reference $r_s[k] \gets P_{\mathrm{dc}}[k] - \tilde{u}[k]$
\Statex \textit{Stage 3: Closed-form control (each device $d \in \{b,s\}$)}
\For{$d \in \{b, s\}$}
  \State $r[k] \gets r_d[k]$; measure the initial energy $E[0]$
  \State Set $\rho_{\mathrm{hi}} \gets 0$; decrease $\rho_{\mathrm{lo}}$
         until $g(\rho_{\mathrm{lo}}) \ge 0$
  \Repeat
    \State $\rho \gets (\rho_{\mathrm{lo}}+\rho_{\mathrm{hi}})/2$
    \State Compute $p^\star[k;\rho]$ by Proposition~1 and project onto $\mathcal{I}_k$, $k = 1,\dots,N$
    \State Compute $g(\rho) = E^\star[N;\rho] - E_{\mathrm{T}}$
    \State Replace $\rho_{\mathrm{lo}}$ or $\rho_{\mathrm{hi}}$ by $\rho$ according to the sign of $g(\rho)$
  \Until{$|g(\rho)| \le \epsilon_E E^{\mathrm{cap}}$ or the iteration limit is reached}
  \State Apply $p_d^\star[k] \gets p^\star[k;\rho]$, $k = 1,\dots,N$
\EndFor
    \end{algorithmic}
\end{algorithm}

\end{document}